\documentclass[final,3p,times,numbers,compress]{elsarticle}   

\usepackage{amsmath,amssymb,stmaryrd,amstext,amsthm}
\usepackage{mathtools}
\usepackage{lipsum}       
\usepackage{bm}	
\usepackage{caption}
\usepackage[hidelinks]{hyperref}
\usepackage{url}
\usepackage{stmaryrd}
\SetSymbolFont{stmry}{bold}{U}{stmry}{m}{n}
\hypersetup{
  pdftitle={Title},
  pdfauthor={Malcolm Ian D Souza, Mahdi Abkar, Navid Zehtabiyan-Rezaie},
}
\usepackage{hypcap}
\usepackage{subcaption}
\usepackage{siunitx}
\usepackage{booktabs}
\usepackage[english]{cleveref}
\usepackage{lineno}
\usepackage{textcomp}
\usepackage{float}
\usepackage{graphicx}
\usepackage{verbatim}
\newcommand{\volsym}{\rlap{\kern.08em--}V}

\usepackage{verbatim}

\def\tsc#1{\csdef{#1}{\textsc{\lowercase{#1}}\xspace}}
\tsc{WGM}
\tsc{QE}
\tsc{EP}
\tsc{PMS}
\tsc{BEC}
\tsc{DE}

\journal{} 

\usepackage{microtype}

\begin{document}

\begin{frontmatter}

\title{On Prandtl’s secondary flows in a wind farm over a two-dimensional hill}

\author{Malcolm Ian D Souza} 
\author{Sina Nozarian}
\author{Mahdi Abkar}
\author{Navid Zehtabiyan-Rezaie\corref{cor1}}
\cortext[cor1]{Corresponding author}
\ead {zehtabiyan@mpe.au.dk}

\address{Department of Mechanical and Production Engineering, Aarhus University, 8200 Aarhus N, Denmark}

\begin{abstract}
As wind farms expand into complex terrain, their flow physics must be better understood. In particular, Prandtl's secondary flows of the second kind, driven by Reynolds stress anisotropy, have received limited attention in wind energy. Large-eddy simulation (LES) captures these motions but cannot separate them from the coexisting terrain-induced secondary flows of the first kind, whereas linear eddy-viscosity Reynolds-averaged Navier-Stokes (RANS) models cannot reproduce the second-kind motions. This study adopts a two-step approach for a six-turbine wind farm containing a two-dimensional Gaussian hill. First, a validated LES framework is used to compare the hill case with an equivalent flat-terrain wind farm. Second, a progressive data-augmented (PDA) RANS model with a non-linear Reynolds stress formulation is used to isolate the second-kind motions by deactivating the responsible correction term. The hill generates first-kind motions through vortex stretching and the tilting of lateral vorticity into the streamwise direction. A sign reversal of these terms over the hill crest produces an oppositely oriented vortex pair in the upper rotor region on the lee side. The Reynolds-stress source term strengthens near the hill, but its effect is masked by the first-kind motions, which decay downstream until the flow resembles the flat case. The PDA RANS model reasonably reproduces the streamwise vorticity and its generating terms, and deactivating its Reynolds stress correction weakens the lee-side vortices, removing almost all streamwise vorticity downstream. Second-kind motions therefore reinforce the terrain-induced vortices and sustain the streamwise vorticity downstream, although the hill has only a marginal effect on them.
\end{abstract}


\begin{keyword}
Wind-farm modeling \sep
Turbine wakes \sep
Complex terrain  \sep
Secondary flows  \sep
Large-eddy simulation \sep
Reynolds-averaged simulation

\end{keyword}

\end{frontmatter}

\section{Introduction} \label{Sec:Introduction}

The wind-energy sector continues to experience rapid growth in both onshore and offshore installations \cite{clifton_research_2022,zhao_global_2026}. Wind turbines operating within the atmospheric boundary layer (ABL) generate wakes characterized by reduced velocity and increased turbulence. While these wakes gradually recover through turbulent mixing, they can accumulate across a wind farm, reducing downstream turbines' power production and increasing their structural loads, thereby impacting both energy yield and operational costs \cite{Stevens2017,porte-agel_wind-turbine_2020}. The continued expansion of wind farms into increasingly complex terrain further complicates wind-farm flow physics. Surface roughness variations associated with vegetation and forestry modify the inflow turbulence structure and wind shear profiles, while topographic features, e.g., hills and valleys, introduce favorable and adverse pressure gradients that strongly influence wake development and recovery \cite{porte-agel_wind-turbine_2020,sun_investigation_2023}. Experimental and numerical investigations have shown that favorable pressure gradients generally enhance wake recovery through increased entrainment and flow acceleration. Conversely, adverse pressure gradients suppress wake recovery and, for sufficiently steep terrain, may lead to flow separation and recirculation \cite{bayron_experimental_2023,dar_experimental_2023,cai_local_2021,elgendi_review_2023}. Previous studies involving wind turbines in both idealized and real complex terrain have shown that topography can significantly affect flow separation characteristics, evolution of turbulence intensity, wake development, and power production \cite{zhang_large-eddy_2022,yan_large-eddy_2026,revaz_effect_2024,liu_large_2021,wang_implications_2023,yan_numerical_2025}. These observations highlight the need for detailed modeling to gain further insights in the complex flow physics linked to the complex interactions between terrain, ABL, and turbines. 

Computational fluid dynamics (CFD) approaches, particularly large-eddy simulation (LES) and Reynolds-averaged Navier-Stokes (RANS) models, have become essential tools for investigating wind-farm flow physics. LES provides a high-fidelity representation of wake dynamics and turbulence structures, with favorable agreement with experimental and field measurements \cite{zhang_large-eddy_2022,shamsoddin_large-eddy_2017}. RANS models provide time-averaged predictions of the wake and power at a fraction of the computational cost, and with suitable closures they show good agreement with LES and field measurements \cite{Eidi2022,baungaard_wind_2022}. Regardless of the approach, most simulations of wind-farm flows in both flat and complex terrain primarily focus on wake characteristics such as velocity deficit, turbulence intensity, and power production. Comparatively limited attention has been directed towards secondary flows developing perpendicular to the streamwise direction, which is primarily associated with the development of streamwise vorticity~\cite{bradshaw_turbulent_1987}. Following the classical taxonomy introduced by Prandtl \cite{prandtl_turbulent_1927}, secondary flows are generally classified into two categories. Secondary flows of the first kind (SF1) are associated with the tilting of lateral vorticity components in the flow into the streamwise direction and stretching of streamwise vorticity \cite{bradshaw_turbulent_1987}, while secondary flows of the second kind (SF2) originate from spatial gradients in the anisotropic Reynolds-stress tensor (RST). Although SF2 typically possess magnitudes of only a few percent of the bulk streamwise velocity, they tend to influence transport processes within the flow \cite{nikitin2021prandtl}. These flows have been extensively investigated in canonical turbulent flows such as ducts and rough-wall channels using direct numerical simulation (DNS) and LES \cite{nikitin_mechanism_2019,vanderwel_instantaneous_2019,vinuesa_secondary_2018,pirozzoli_turbulence_2018}. In the context of wind energy, our recent work demonstrated their presence within turbine wakes, leading to the generation of streamwise vorticity and vertical transport of the low-momentum wake region \cite{zehtabiyan-rezaie_secondary_2024}.

SF1 generated by idealized three-dimensional hills have previously been investigated in canonical flows \cite{mason_trailing_1987,hobson_trailing_1997}. However, the interaction between SF1 and SF2 within wind farms in complex terrain remains largely unexplored. LES can capture both kinds, as it directly resolves the anisotropic turbulent structures from which SF2 originates. Yet, because both kinds coexist in the resolved LES field, SF1 easily masks the comparatively weak SF2, and LES alone provides no direct means of separating their contributions. Our progressive data-augmented (PDA) RANS model~\cite{amarloo_progressive_2024} offers a route to such an isolation. The model extends the $k$--$\omega$--SST closure with two independent corrective terms. The first term improves the prediction of the eddy viscosity and, hence, the wake recovery. The second term adds a nonlinear contribution to the Reynolds stress, which produces the stress anisotropy that drives SF2. Since the two terms are independent, the secondary-flow term can be switched off while the eddy-viscosity correction stays active. A simulation without this term then contains only the terrain-induced SF1, and its comparison with a simulation with both terms active isolates the contribution of SF2, including its interaction with SF1.

The present work thus adopts a two-step approach. First, a validated OpenFOAM-based LES framework is used to compare a six-turbine wind farm containing a two-dimensional Gaussian hill, with an identical wind farm over flat terrain, characterizing how the terrain modifies the flow. Second, our PDA RANS model~\cite{amarloo_progressive_2024} is employed to assess the interaction of SF2 with the terrain-induced SF1, and to identify their impact on the wake development within the wind farm.
The remainder of the paper is structured as follows: Section \ref{Sec:Method} presents the numerical methodology, computational domains, and boundary conditions. Section \ref{Sec:Results} presents and discusses the simulation results, while Section \ref{Sec:Conclusions} summarizes the main conclusions and recommendations for future work.

\section{Methodology} \label{Sec:Method}

In this section, the LES framework implemented in OpenFOAM with the wall-adapting local eddy-viscosity (WALE) model \cite{nicoud_subgrid-scale_1999} is introduced. The PDA RANS framework to capture secondary flow structures is adopted, and the interested reader is suggested to refer to Ref.~\cite{amarloo_progressive_2024} for more information. The PDA RANS model hereafter will be referred to as $k$--$\omega$--SST--PDA. Finally, the numerical setups adopted for the study are described, including details of the computational grids and imposed inflow conditions.

\subsection{LES framework}
\label{sec:LESframework}

The filtered mass and momentum conservation equations for the unsteady motion of an incompressible fluid in the LES framework can be written as

\begin{equation}
\label{eq:Mass_LES}
\partial_i \tilde{u}_i = 0,
\end{equation}
\begin{equation}
\label{eq:Momentum_LES}
\partial_t \tilde{u}_i
+
\tilde{u}_j \partial_j \tilde{u}_i
=
-\frac{1}{\rho}\partial_i \tilde{p}
+
\partial_j \left( 2 \nu \tilde{S}_{ij} - \tau_{ij} \right)
+
\tilde{f}_i,
\end{equation}
where $i,j = 1,2,3$ correspond to the streamwise ($x$), spanwise ($y$), and vertical ($z$) directions respectively. Here, $\tilde{u}_i$ denotes the filtered velocity, with components $\tilde{u}$, $\tilde{v}$, and $\tilde{w}$ in the $x$, $y$, and $z$ directions, respectively, $\tilde{p}$ is the filtered pressure, $\tilde{S}_{ij} = \frac{1}{2}\left(\partial_j \tilde{u}_i + \partial_i \tilde{u}_j\right)$ is the filtered strain-rate tensor, and $\tau_{ij} = \widetilde{u_i u_j} - \tilde{u}_i \tilde{u}_j$ represents the subgrid-scale (SGS) stress tensor. The SGS stresses are closed using the WALE model \cite{nicoud_subgrid-scale_1999} implemented within OpenFOAM. The turbine forces are represented through $\tilde{f}_i$ using a filtered actuator disk \cite{shapiro_filtered_2019}.
Near-wall turbulence is not resolved directly; instead, the wall shear stress is imposed through a rough logarithmic wall model \cite{mukha_library_2019}.

\subsection{Progressive data-augmented RANS framework}

The Reynolds-averaged mass and momentum conservation equations for the steady motion of an incompressible fluid can be written as

\begin{equation}
\label{eq:Mass}
\partial_i \bar{u}_i = 0,
\end{equation}
\begin{equation}
\label{eq:Momentum}
\bar{u}_j \partial_j \bar{u}_i
=
-\frac{1}{\rho}\partial_i \bar{p}
+
\partial_j \left( 2 \nu \bar{S}_{ij} - R_{ij} \right)
+
\bar{f}_i,
\end{equation}
where $\bar{u}_i$ denotes the mean velocity vector with components $\bar{u}$, $\bar{v}$, and $\bar{w}$, $\bar{p}$ is the mean pressure, $\bar{S}_{ij} = \frac{1}{2}(\partial_i \bar{u}_j + \partial_j \bar{u}_i)$ corresponds to the mean strain-rate tensor, and $R_{ij}$ represents RST \cite{Pope2000}. Turbine effects are represented using an actuator disk model \cite{calaf2010large} via $\bar{f}_i$.

The Reynolds stresses are evaluated as

\begin{equation}
\label{eq:AijSF}
R_{ij}
=
-2 \nu_t
\left[
\bar{S}_{ij}
-
C_{\text{SF}}
\frac{
\left(
\bar{S}_{ik}\bar{\Omega}_{kj}
-
\bar{\Omega}_{ik}\bar{S}_{kj}
\right)
}{\omega}
\right]
+
\frac{2}{3} k \delta_{ij},
\end{equation}
with the eddy viscosity defined as
\begin{equation}
\label{eq:nutModel}
\nu_t
=
\frac{a_1 k}
{\text{max}(a_1 \omega, F_2 \bar{S})},
\end{equation}
where $\bar{\Omega}_{ij} = \frac{1}{2}(\partial_i \bar{u}_j - \partial_j \bar{u}_i)$ is the mean rotation-rate tensor, and $C_{SF}$ = 1.4 is the coefficient controlling the strength of the correction~\cite{amarloo_progressive_2024}, $k$ denotes the turbulent kinetic energy (TKE), and $\omega$ denotes the specific dissipation rate. The parameter $a_1$ is a model constant with a value of 0.31, while $F_2$ represents the blending function employed in the original $k$--$\omega$--SST model \cite{menter1994two}.

The transport equations for $k$ and $\omega$ are given by
\begin{equation}
\label{eq:tkeModel}
\partial_j \left( \bar{u}_j k \right)
=
P_k
-
\beta^* \omega k
+
\partial_j
\left[
\left(
\nu + \sigma_k \nu_t
\right)
\partial_j k
\right]
+
S_k,
\end{equation}
\begin{equation}
\label{eq:omegaModel}
\partial_j \left( \bar{u}_j \omega \right)
=
\frac{\gamma}{\nu_t} P_k (1+C_{P\omega} \chi)
-
\beta \omega^2
+
\partial_j
\left[
\left(
\nu + \sigma_\omega \nu_t
\right)
\partial_j \omega
\right]
+
CD_{k\omega},
\end{equation}
where $P_k = \partial_i \bar{u}_j (2 \nu_t \bar{S}_{ij})$ corresponds to the production of TKE, and $S_k$ is a physical sink term to account for the turbine-induced forces~\cite{zehtabiyanrezaie2023extended}. The coefficient $C_{P\omega}=1.05$ controls the strength of the correction applied to the production term in the $\omega$ transport equation, and $\mathcal{X}$ denotes a linear activation function formulated based on the shear-stress transport (SST) reflection mechanism within the $k$--$\omega$--SST turbulence model~\cite{amarloo_progressive_2024}.

\subsection{Description and simulation setup of wind-farm cases}
\label{sec:numSetup}

\begin{figure}[!htbp]
    \centering
    \includegraphics[width=\linewidth]{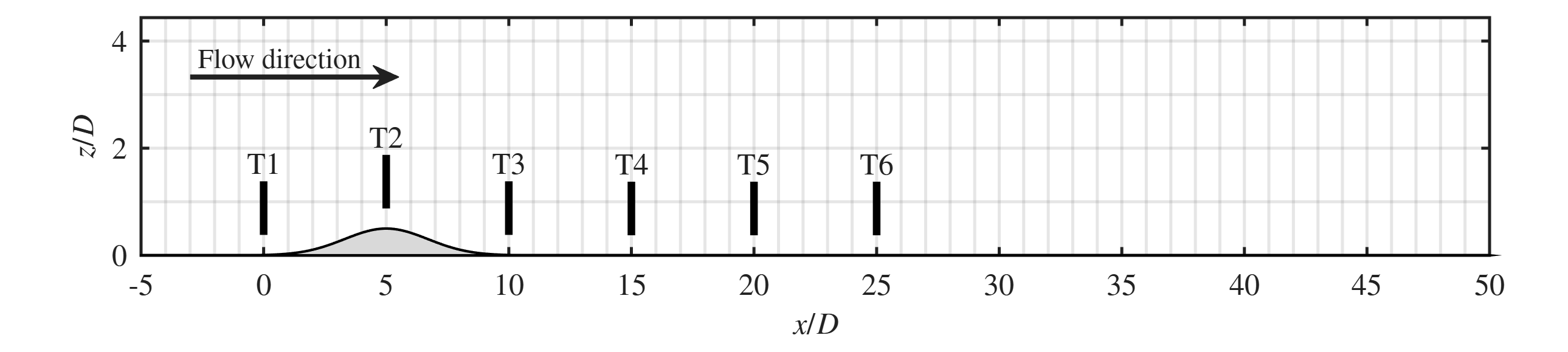}
    \caption{Schematic of the hill case considered in this study. The turbine positions are indicated by the black rectangles.}
    \label{fig:Layout}
\end{figure}

In this study, a six-turbine wind farm situated over a two-dimensional Gaussian hill is considered to investigate the influence of terrain on the development of SF2. The hill is defined as
\begin{equation}
    z(x) = H~\exp\left[-\left(\frac{x-x_0}{L}\right)^2~\ln2\right],
\end{equation}
where $H$ is the hill height and $L$ denotes the distance from the hill center to the location where the hill height reduces to half of $H$. $x_0$ denotes the position at which the hill is centered, and in the present case $x_0 = 5D$, where $D=80$ m is the turbine's rotor diameter. The hill has $H = 40$ m and $L = 160$ m, corresponding to a mean slope of $s = H/(2L) = 0.125$, which is sufficiently gentle to avoid flow separation according to commonly accepted criteria~\cite{wood_onset_1995,finnigan1988air}. The first turbine row is located $5D$ upstream of the hill top, and the streamwise turbine spacing is $5D$. The hub height is $z_{hub}=70$ m, and all turbines operate with an axial induction factor of $a=0.25$ under inflow conditions corresponding to a hub-height velocity of $8$ m/s and a streamwise turbulence intensity of $6.8$\%. Figure \ref{fig:Layout} illustrates the configuration. 

The LES is performed using the \texttt{pimpleFoam} solver from the open-source OpenFOAM-v2312 package \cite{weller1998tensorial,openfoam_v2312}. Time integration uses the second-order backward scheme, and spatial derivatives are discretized with second-order central differencing \cite{jasak1996error}. The time step is adjusted adaptively to keep the maximum Courant--Friedrichs--Lewy (CFL) number \cite{courant1928} below 0.5. Statistics are collected over 30 flow-through times (FTTs), after an initial transient of 10 FTTs is discarded. The computational domain consists of a $2400\,\mathrm{m}$ long recycling zone followed by a $4400\,\mathrm{m}$ long wind farm zone, with a spanwise width of $800\,\mathrm{m}$ and a height of $360\,\mathrm{m}$. The hill is introduced by a spline-based deformation of the lower boundary within the wind-farm zone. A uniform grid with $\Delta x = 10\,\mathrm{m}$ and $\Delta y = \Delta z = 5\,\mathrm{m}$ is used, which has been deemed sufficient for reproducing turbulent ABL flows using LES \cite{wurps_grid-resolution_2020} and is comparable to resolutions used in LES of turbine wakes over complex terrain \cite{wise_meso_2022}. This yields $D/\Delta y = D/\Delta z = 16$ grid points across the rotor, exceeding the minimum of eight points shown to give grid-independent wake statistics with the actuator disk model \cite{wu_large-eddy_2011}. The inflow is generated using the recycling inlet zone (with a roughness length to boundary-layer height ratio $z_0/\delta$ = $6.8\times10^{-6}$) located prior to the main computational domain, which generates a statistically stationary turbulent ABL inflow for the wind farm by mapping instantaneous flow fields onto the inlet from a location $2400\,\mathrm{m}$ downstream of the inlet at every time step. The spanwise extent consists of two turbine rows in the wind farm zone with a lateral spacing of $5D$, whose results are spanwise-averaged. A stress-free, impermeable condition is imposed at the top boundary, cyclic conditions are imposed on the lateral boundaries, and a rough-wall wall function described in Section \ref{sec:LESframework} is employed at the ground surface. For comparison, LES is also performed for an identical wind farm on flat terrain, and is referred to as the flat case hereafter. The LES framework has been validated for simulating wind turbine wakes over topography and the computational setup and results are presented in \hyperref[App1:LESvalidation]{Appendix 1} for the interested reader.

For the RANS simulations, the \texttt{simpleFoam} solver from the open-source OpenFOAM-v2312 package \cite{weller1998tensorial,openfoam_v2312} is employed. The computational domain measures $4400\,\mathrm{m} \times 400\,\mathrm{m} \times 355\,\mathrm{m}$ in the streamwise, spanwise, and vertical directions, respectively. A grid resolution of $234 \times 40 \times 58$ is adopted based on a grid-independence study; further details are provided in \hyperref[App2:Grid_convergence]{Appendix 2}. The mean streamwise velocity and TKE inlet profiles are aligned with LES inflow generated in this study. A stress-free, impermeable condition is imposed at the top boundary, cyclic conditions are imposed on the lateral boundaries, and rough-wall functions based on the aerodynamic roughness height $z_0$ from the OpenFOAM \texttt{atmBoundaryLayer} class are employed at the ground surface. The presented RANS framework has previously been validated for application in wind-farm simulations situated on flat terrain, and the interested reader is referred to Ref. \cite{amarloo_progressive_2024} for further details. In addition, its application to wind farms situated on topography is validated against the LES framework, and the results are presented in \hyperref[App3:ValidationRANS]{Appendix 3}.

\section{Results and discussion} \label{Sec:Results}
\begin{figure}[!htbp]
    \centering
    \includegraphics[width=1.0\linewidth]{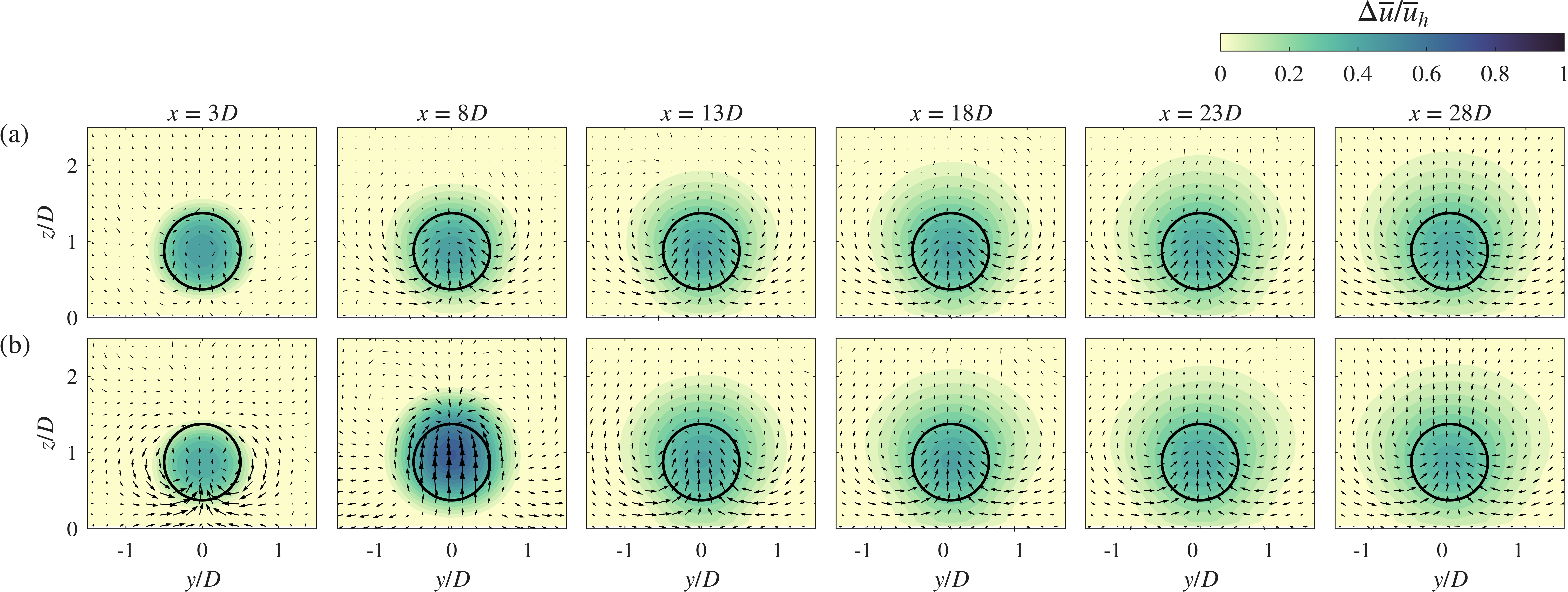}
    \caption{Contours of normalized streamwise velocity deficit and arrows of in-plane velocity deficits, 3D downstream of each turbine for the (a) flat case, and (b) hill case, with LES. Black circle represents the rotor disk. Vectors of in-plane velocity deficits have been plotted with the same scale.}
    \label{fig:deficits_IPV_hillconfig1}
\end{figure}

This section examines how complex terrain affects flow within the wind farm by analyzing the results of the case described in Section~\ref{sec:numSetup} with LES. Figure \ref{fig:deficits_IPV_hillconfig1} shows the contours of streamwise velocity deficit (normalized by the mean streamwise velocity at hub height, $\overline u_h$) and the in-plane velocity deficit vectors for the considered cases. The contours are extracted $3D$ downstream of each turbine. The velocity deficits are calculated as

\begin{subequations}
    \begin{equation}
    \Delta \bar{u} = \overline{u}_{NT}(x,y,z)-\overline{u}_T(x,y,z), \\
    \end{equation}
    \begin{equation}
    \Delta \overline{v} = \overline{v}_T(x,y,z)-\overline{v}_{NT}(x,y,z),
    \end{equation}
    \begin{equation}
        \Delta \overline{w} = \overline{w}_T(x,y,z)-\overline{w}_{NT}(x,y,z),
    \end{equation}
\end{subequations}
where the subscript T denotes the inclusion of turbines in the simulation domain, and NT denotes no turbines in the simulation domain. In-plane velocity deficits are presented to assess the impact of the terrain on the turbine wake. Moreover, with a common vector scale, the strong vertical velocities near the hill would otherwise dominate the plot and obscure the weaker in-plane motions elsewhere.

In the hill case, the wake downstream of turbine 1 recovers more rapidly, resulting in a smaller velocity deficit than those observed at other turbine locations and in the flat-terrain case. Conversely, for the wake behind turbine 2, which is located at the hill crest, the adverse pressure gradient results in a stronger velocity deficit due to reduced recovery. On the lee side, the terrain induces a strong downward flow. However, the in-plane velocity deficit at $x = 8D$ points upward, indicating that the low-momentum wake is deflected downward less than the surrounding flow. The in-plane velocity deficit vectors also exhibit rotational patterns around the wake, suggesting the presence of streamwise-vorticity structures, which are examined in more detail below. 

\begin{figure}[!htbp]
    \centering
    \includegraphics[width=1.0\linewidth]{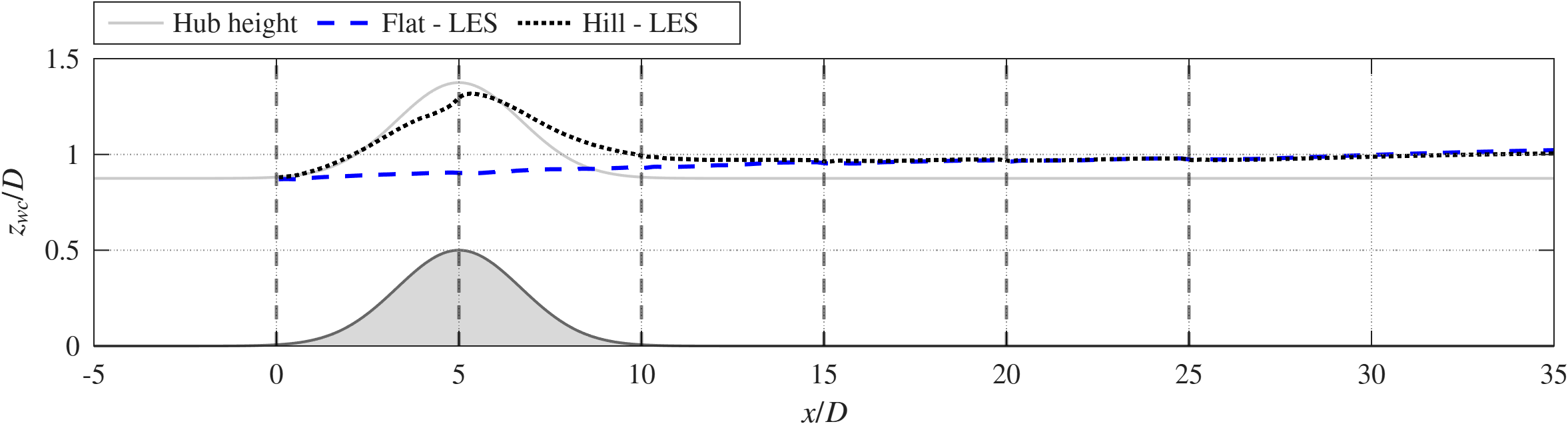}
    \caption{Normalized vertical location of the wake center for the considered cases. Dashed lines indicate the turbine positions.}
    \label{fig:WakeCentre_alongX}
\end{figure}

In the flat case, the in-plane velocities are attributed to SF2, which have been shown to shift the wake center upward \cite{zehtabiyan-rezaie_secondary_2024}. Over the hill, the in-plane velocities are stronger, owing mainly to the terrain-following vertical motion of the flow, and SF1 induced by the curvature of the topography, both of which contribute to the vertical displacement of the wake. Figure~\ref{fig:WakeCentre_alongX} shows the vertical position of the wake center across the wind farms. The wake center height is defined as the deficit-weighted centroid of the velocity deficit over a circular region of radius $r_s$ centred on the hub~\cite{Howland2016WakeSO} as

\begin{equation}
  z_{wc}(x) = \frac{\displaystyle\sum_{\substack{r_i < r_s}} \Delta \overline u_i \, V_i \, z_i}
                {\displaystyle\sum_{\substack{r_i < r_s}} \Delta \overline u_i \, V_i},
  \qquad
  r_i = \sqrt{y_i^2 + \left(z_i - z_{hub}\right)^2},
  \label{eq:wake_centre}
\end{equation}
where $V_i$ is the cell volume.

Downstream of the hill, the wake center follows a similar trajectory to the flat case, with a minuscule upward shift beyond the last turbine. From these results alone, it is not possible to isolate the effect of the hill on SF2.

To better understand how the hill affects the secondary flows, we turn to the streamwise vorticity, which as described previously, is associated with the development of such flows \cite{bradshaw_turbulent_1987}. Applying the curl operator to the Reynolds-averaged momentum equation gives the mean vorticity transport equation as
\begin{equation}
  \overline{u}_j \partial_j \overline{\omega}_i
= \partial_j \left(\nu \partial_j \overline{\omega}_i \right)
+ \overline{\omega}_j \partial_j \overline{u}_i
- \epsilon_{ilk} \partial_l \left(\partial_j R_{kj} \right)
+ \epsilon_{ilk} \partial_l f_k,
\label{eq:vorticityTransport}
\end{equation}
where $\overline{\omega}_i = \epsilon_{ilk} \partial_l \overline{u}_k$ is the mean vorticity and $\epsilon_{ilk}$ is the alternating tensor. From left to right, the terms represent advection, viscous diffusion, vortex stretching and tilting, a source term arising from spatial gradients of the Reynolds stresses, and another source term arising from the turbine forces. Only the streamwise component ($i = 1$) is considered for the mean vorticity transport equation in the following analysis.

\begin{figure}[!htbp]
    \centering
    \includegraphics[width=\linewidth]{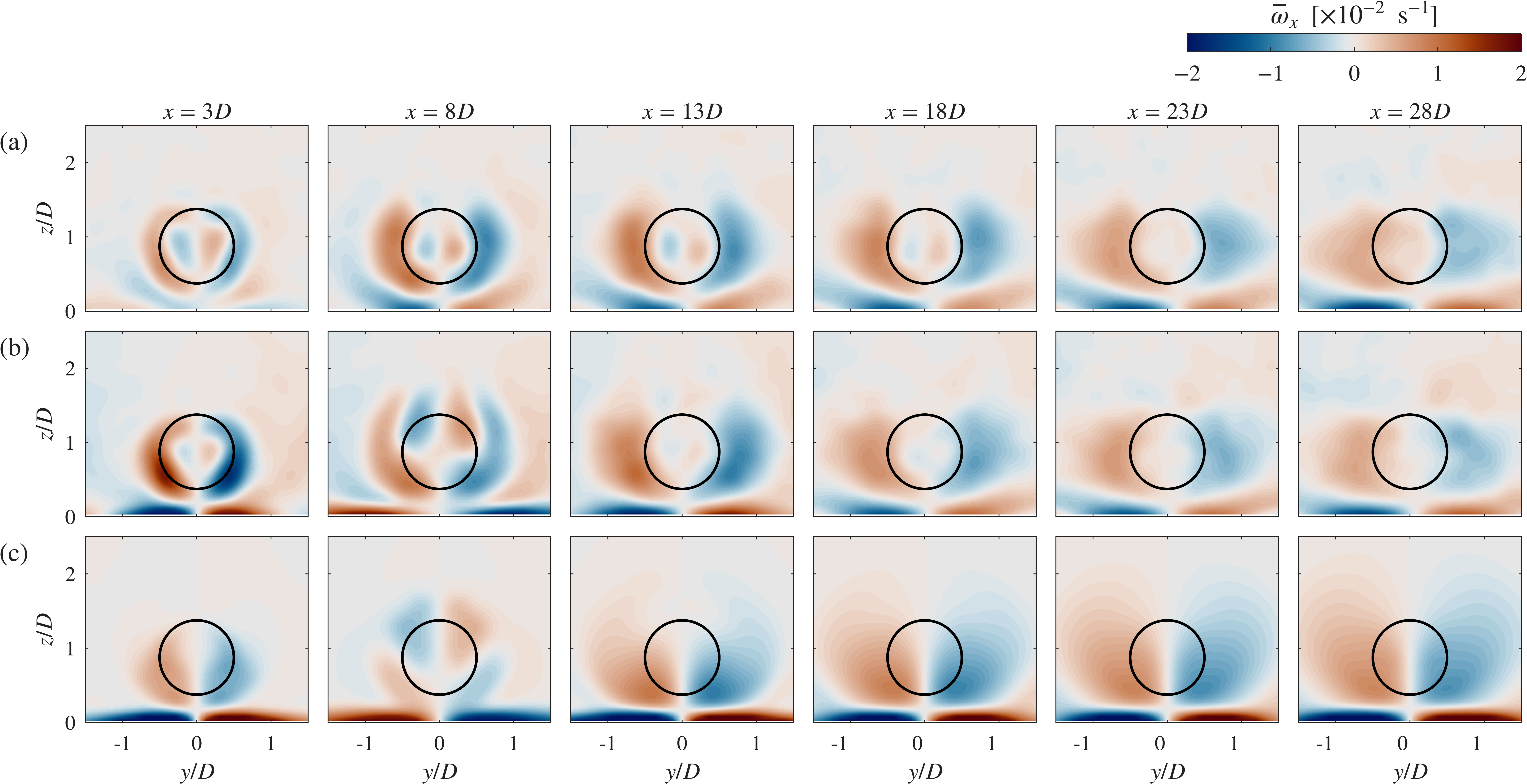}
    \caption{Contours of mean streamwise vorticity, 3D downstream of each turbine for the (a) flat case with LES, (b) hill case with LES, and (c) hill case with $k$--$\omega$--SST--PDA. Black circle represents the rotor disk.}
    \label{fig:streamwiseVorticity_hillconfig1}
\end{figure}

Since SF1 and SF2 coexist in the LES, their individual effects on the flow cannot be isolated directly, as the terms in Eq.~\eqref{eq:vorticityTransport} interact nonlinearly. As described earlier, the $k$--$\omega$--SST--PDA model~\cite{amarloo_progressive_2024} offers a way to separate them. First, however, the effect of the hill on the streamwise vorticity is examined, together with the ability of the model to reproduce it. Figure~\ref{fig:streamwiseVorticity_hillconfig1} presents contours of the mean streamwise vorticity at $3D$ downstream of each turbine for the considered cases. In the flat case, multiple counter-rotating vortex pairs develop and strengthen with downstream distance, before weakening slightly and spreading spatially beyond $x = 18D$. The hill case, in contrast, exhibits substantially stronger streamwise vorticity on the windward side of the hill, with the vortex pair in the rotor region both strengthening and expanding. This is also evident in Figure~\ref{fig:deficits_IPV_hillconfig1}, where the in-plane velocity vectors near the rotor edge circulate in the opposite sense to those further downstream. In the hill case, these structures are primarily SF1, arising from the stretching and tilting of existing vorticity as the flow accelerates over the hill. In particular, the lateral vorticity of the actuator-disk shear layer is tilted into the streamwise direction, intensifying the streamwise vorticity around the wake. Further downstream, the streamwise vorticity gradually decays and approaches that of the flat case, as the terrain-induced vorticity is no longer sustained. The $k$--$\omega$--SST--PDA model~\cite{amarloo_progressive_2024} reasonably reproduces the vortex pair, but concentrates its strength in the lower half of the rotor, whereas in the LES it is strongest around rotor mid-height.

\begin{figure}[!htbp]
    \centering
    \includegraphics[width=0.75\linewidth]{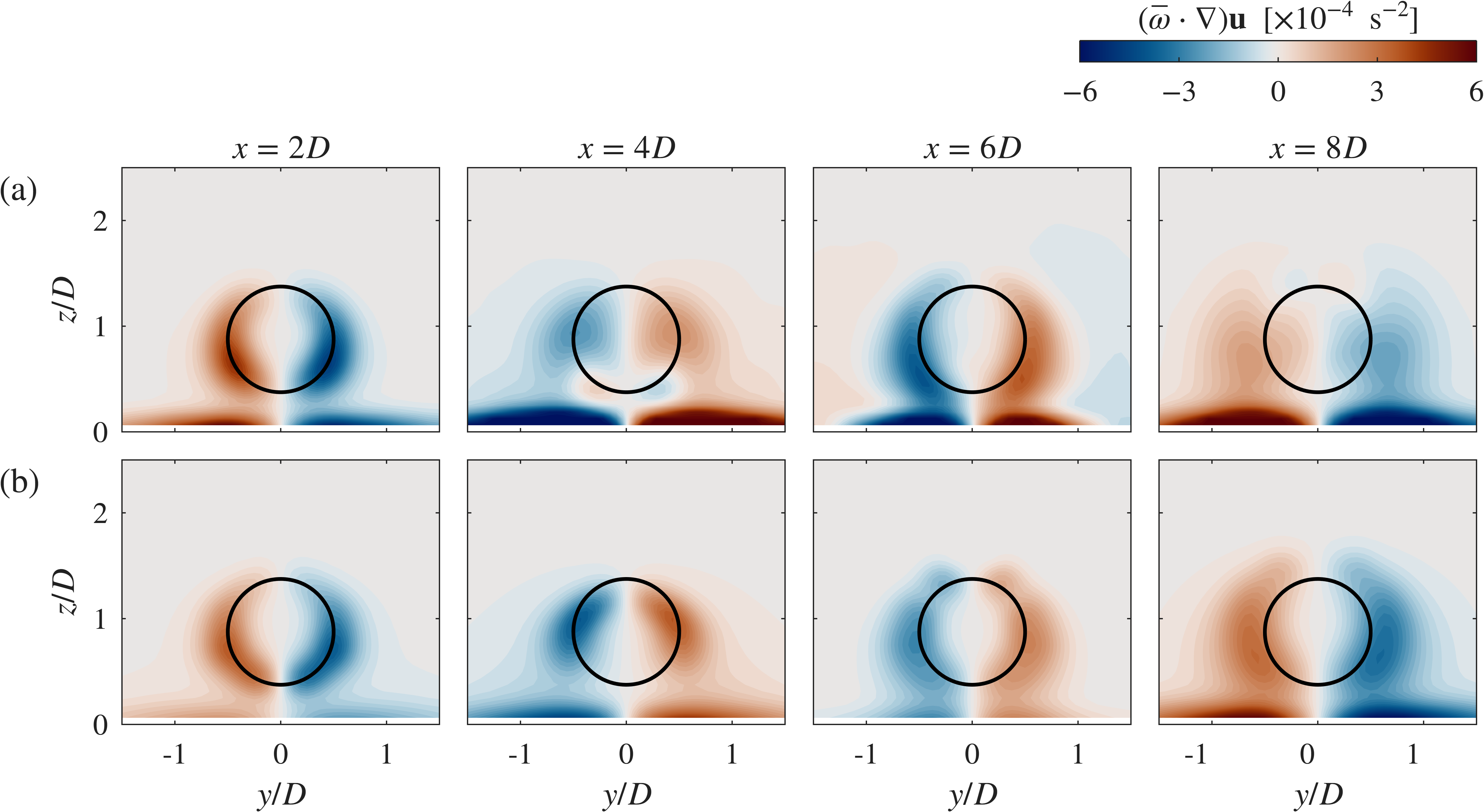}
    \caption{Contours of mean streamwise vorticity stretching and tilting term at streamwise locations around and over the hill with (a) LES and (b) $k$--$\omega$--SST--PDA. Black circle represents the rotor disk.}
    \label{fig:vorticityStretch_hillconfig1}
\end{figure}

To investigate the mechanisms contributing to streamwise vorticity generation around the hill, Figure \ref{fig:vorticityStretch_hillconfig1} presents the combined stretching and tilting contribution at selected streamwise locations, which as described before, are responsible for the generation of SF1 \cite{bradshaw_turbulent_1987}. The streamwise stretching and tilting term, when expanded, takes a formulation as
\begin{equation}
    \overline{\omega}_j \, \partial_j \overline{u} = \overline{\omega}_x \partial_x \overline{u} + \overline{\omega}_y \partial_y \overline{u} + \overline{\omega}_z \partial_z \overline{u},
\end{equation}
where the first term represents the stretching of streamwise vorticity due to streamwise velocity gradients, while the remaining terms correspond to the tilting of spanwise and vertical vorticity components into the streamwise direction. As the flow moves over the hill, existing streamwise vorticity is stretched, and spanwise and vertical vorticity components are tilted into the streamwise direction, explaining the strong counter-rotating vortex pair observed at the streamwise position $3D$ in Figure \ref{fig:streamwiseVorticity_hillconfig1}. As the flow approaches the hill crest at $4D$, the combined term reverses sign, weakening the existing streamwise vorticity. This behavior persists until approximately $6D$, beyond which the term reverses sign once again and begins reinforcing the streamwise vortex structures. The strong injection of vorticity associated with this sign reversal generates the vortex pair of opposite orientation, visible in the upper rotor region on the lee side of the hill at the streamwise position $8D$ in Figure \ref{fig:streamwiseVorticity_hillconfig1}. The $k$--$\omega$--SST--PDA model~\cite{amarloo_progressive_2024} reasonably predicts the stretching and tilting terms, albeit with some underprediction compared with the LES, which explains the weaker streamwise vorticity upstream of the hill crest in Figure~\ref{fig:streamwiseVorticity_hillconfig1}. This is expected, since these terms depend only on the mean velocity field and are therefore within reach of conventional eddy-viscosity RANS models.

\begin{figure}[!htbp]
    \centering
    \includegraphics[width=1.0\linewidth]{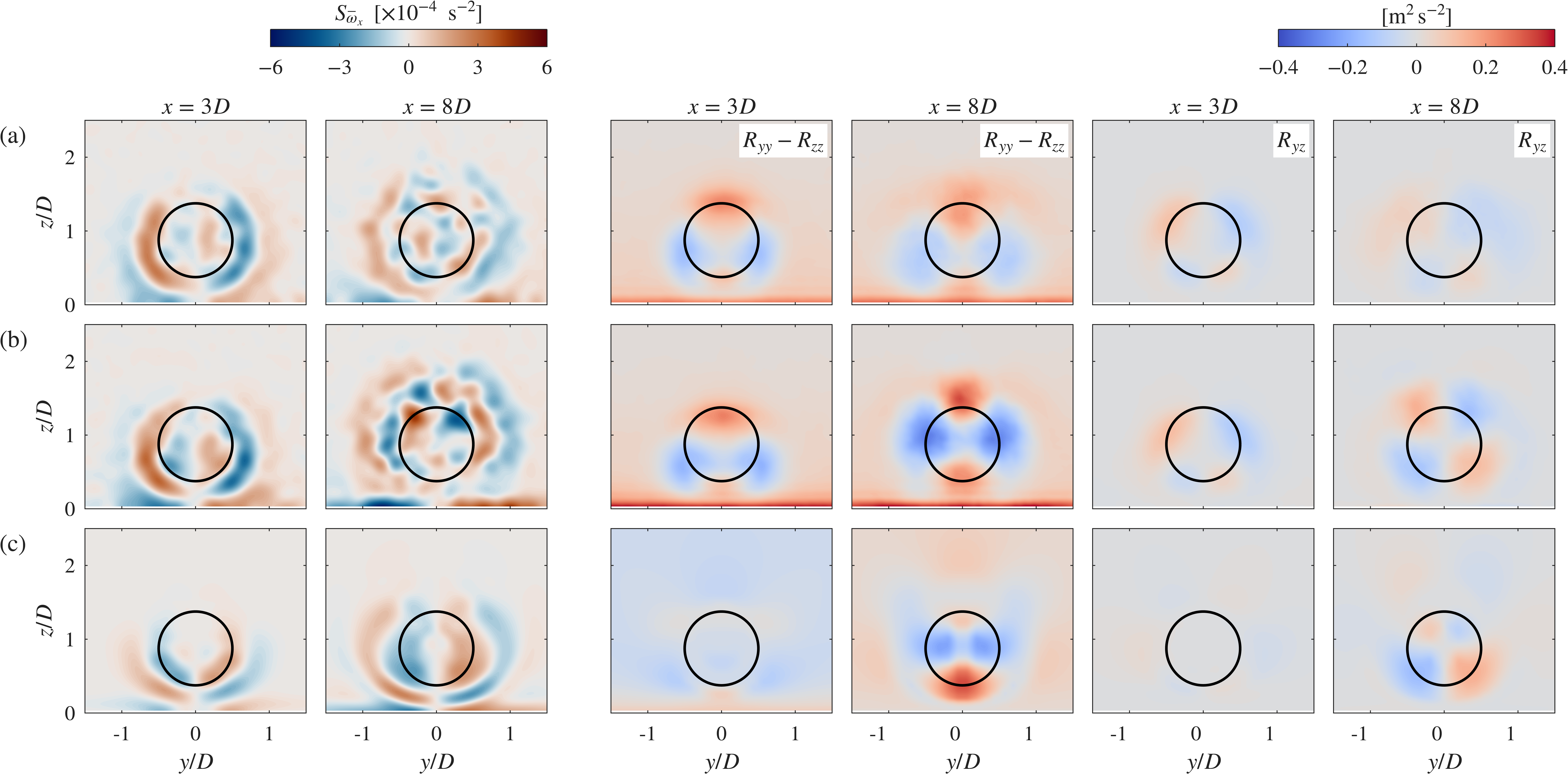}
    \caption{Contours of mean streamwise vorticity source term associated with the spatial gradients of Reynolds stresses, difference in normal stresses ($R_{yy} - R_{zz}$), and shear stress ($R_{yz}$), 3D downstream of the first two turbines for (a) the flat case with LES, (b) the hill case with LES, and (c) the hill case with $k$--$\omega$--SST--PDA. Black circle represents the rotor disk.}
    \label{fig:vorticitySource_hillconfig1}
\end{figure}

To examine how the hill influences SF2, Figure~\ref{fig:vorticitySource_hillconfig1} shows the Reynolds-stress source term in the mean streamwise vorticity equation, together with the normal stress difference ($R_{yy} - R_{zz}$) and the shear stress ($R_{yz}$). The contours are extracted $3D$ downstream of the turbines around the hill. The source term is defined as the streamwise component of $- \epsilon_{ilk} \partial_l \left(\partial_j R_{kj} \right)$, which simplifies to the following form:

\begin{equation}
    S_{\overline{\omega}_x} = \partial_y\partial_z(R_{yy} - R_{zz}) + (\partial_z \partial_z - \partial_y \partial_y)R_{yz} + \partial_x(\partial_z R_{xy} - \partial_y R_{xz}).
    \label{eq:SourceTerm}
\end{equation}

In the present case, the source term increases slightly at $3D$ and $8D$, corresponding to the regions around the hill. Of particular interest at $8D$ is the strengthening of the source-term pairs that coincide with the opposite-sign vortex structures in Figure~\ref{fig:streamwiseVorticity_hillconfig1}, seen in both the LES and the $k$--$\omega$--SST--PDA model~\cite{amarloo_progressive_2024}. The model reasonably reproduces the source term at both positions, but does not capture the pair within the rotor region seen in the LES. The model also has difficulty predicting the source term and the associated Reynolds stresses behind the first turbine, although it captures the general trend. Ultimately, the contribution of the source term to the resulting vorticity cannot be inferred from its magnitude alone, since it interacts with the advection and diffusion terms. Moreover, the strong streamwise vorticity from SF1 dominates the flow field and largely masks the weaker SF2, consistent with Ref. \cite{humphrey_turbulent_1981}.

\begin{figure}[!htbp]
    \centering
    \includegraphics[width=\linewidth]{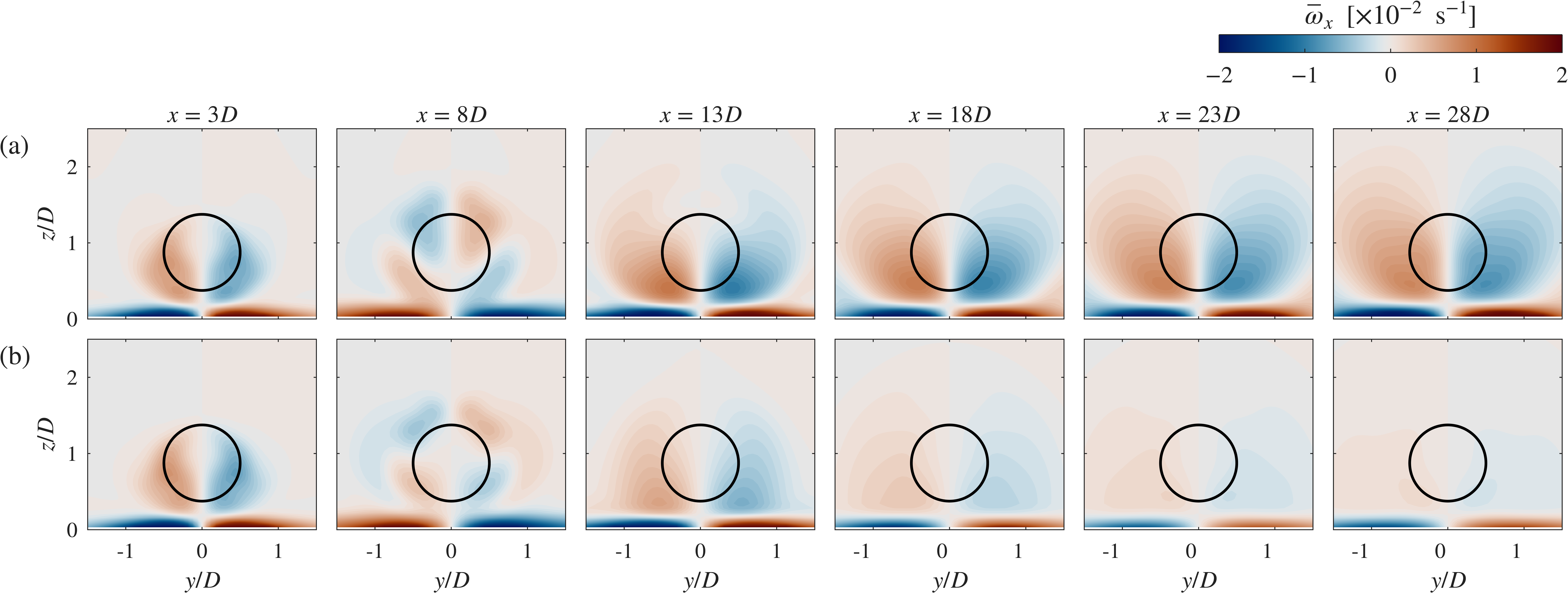}
    \caption{Contours of mean streamwise vorticity, 3D downstream of each turbine for the hill case with $k$--$\omega$--SST--PDA and Reynolds stress correction (a) activated, and (b) deactivated. Black circle represents the rotor disk.}
    \label{fig:streamwiseVorticity_hillconfig1_SfIIComparison}
\end{figure}

To understand the effect of SF2, the hill case is repeated with the Reynolds stress correction deactivated in the $k$--$\omega$--SST--PDA model~\cite{amarloo_progressive_2024}. Since the resulting linear eddy-viscosity formulation cannot generate SF2, the difference between the two simulations can shed light into how these motions contribute to the mean flow over the hill.
Figure \ref{fig:streamwiseVorticity_hillconfig1_SfIIComparison} displays contours of the mean streamwise vorticity at $3D$ downstream of each turbine for the hill case with the standard $k$--$\omega$--SST--PDA model~\cite{amarloo_progressive_2024} and with the Reynolds stress correction deactivated. With the correction deactivated, the streamwise vorticity decreases slightly on the windward side of the hill. The effect is more pronounced on the lee side, where the opposite-sign vortex pair is weaker and less spatially extended, and the vortex pair in the lower rotor region is also weakened. Further downstream, the streamwise vorticity decays almost entirely, since the terrain-induced vorticity is no longer sustained.

\begin{figure}[!htbp]
    \centering
    \includegraphics[width=1.0\linewidth]{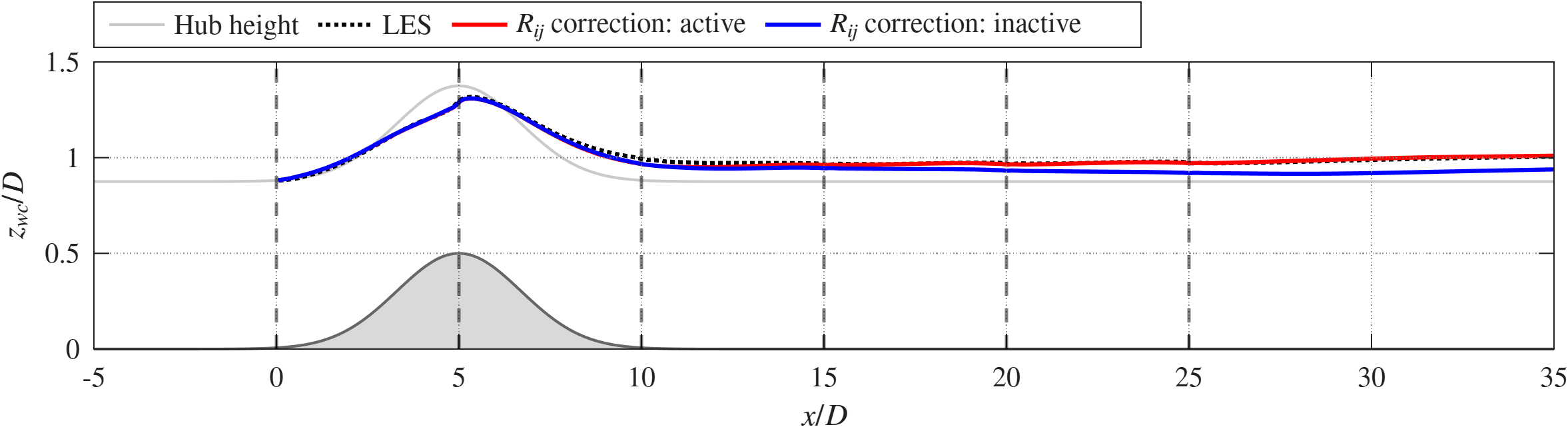}
    \caption{Normalized vertical location of the wake center for the hill case with $k$--$\omega$--SST--PDA and active/inactive $R_{ij}$ correction. Dashed lines indicate the turbine positions.}
    \label{fig:WakeCentre_alongXNoSF}
\end{figure}

Since SF2 lifts the turbine wake \cite{zehtabiyan-rezaie_secondary_2024}, Figure~\ref{fig:WakeCentre_alongXNoSF} compares the wake center position across the wind farm predicted by the $k$--$\omega$--SST--PDA model~\cite{amarloo_progressive_2024} with the Reynolds stress correction activated and deactivated, together with the LES result for the hill case. The $k$--$\omega$--SST--PDA model captures the lifting of the wake center well compared with the LES. Around the hill, the two RANS predictions are nearly identical, indicating that the wake displacement there is governed by SF1 rather than by SF2. Further downstream, once the SF1 has decayed, the wake center remains at a fixed height when the correction is deactivated but continues to rise when it is active, confirming that SF2 are responsible for the lifting of the wake in this region.

\section{Conclusions} \label{Sec:Conclusions}

This study investigated the interaction between terrain-induced SF1 and Reynolds-stress-driven SF2 in a six-turbine wind farm containing a two-dimensional Gaussian hill. A two-step approach was adopted. First, a validated OpenFOAM-based LES framework was used to compare the hill case with an equivalent flat-terrain wind farm. Second, a progressive data-augmented $k$--$\omega$--SST model with a nonlinear Reynolds stress formulation was used to assess the impact of SF2, by deactivating the Reynolds stress correction responsible for them. The LES showed that the hill generates strong SF1, driven by the tilting of spanwise and vertical vorticity into the streamwise direction, along with vortex stretching. A sign reversal of the combined stretching and tilting term over the hill crest produced an oppositely oriented counter-rotating vortex pair in the upper rotor region on the lee side. The SF1 decayed with downstream distance, and the flow and wake-center trajectory approached those of the flat case. The Reynolds-stress source term strengthened slightly around the hill, but its effect was largely masked by the stronger SF1.

The $k$--$\omega$--SST--PDA model reasonably captured the structures and trends associated with the streamwise vorticity, the combined stretching and tilting term, and the Reynolds-stress source term, although discrepancies in their strength and spatial distribution remained. Deactivating the Reynolds stress correction weakened the lee-side vortex structures and caused the streamwise vorticity to decay almost entirely further downstream. This indicates that SF2 reinforce the SF1 near the hill, and are the main source of the streamwise vorticity that persists in the downstream part of the wind farm. The hill itself, however, has only a marginal effect on the SF2 within the studied cases. Given its substantially lower computational cost, the $k$--$\omega$--SST--PDA model therefore offers a promising means of studying secondary flows in wind farms over complex terrain, where LES alone cannot separate the two kinds. It should be noted that the finding that the hill has only a marginal effect on SF2 is based on a single hill geometry and location. Future work should therefore focus on  investigating the sensitivity of these findings to variations in hill shape, slope, and position within the wind farm, as well as to more complex three-dimensional terrain geometries.

\section*{CRediT authorship contribution statement}

\textbf{Malcolm Ian D Souza}: Software, Investigation, Validation, Formal analysis, Visualization, Data curation, Writing - original draft. \textbf{Sina Nozarian}: Software, Writing - review and editing. \textbf{Mahdi Abkar}: Conceptualization, Methodology, Funding acquisition, Project administration, Supervision, Writing - review and editing. \textbf{Navid Zehtabiyan-Rezaie}: Conceptualization, Methodology, Project administration, Resources, Supervision, Writing - review and editing.


\section*{Data availability statement}
The data that support the findings of this study are available from the corresponding author upon reasonable request.

\section*{Declaration of generative AI and AI-assisted technologies in the manuscript preparation process}
During the preparation of this work, the first author used Claude (Anthropic) to refine the language and readability of the manuscript. After using this tool, the authors reviewed and edited the content as needed and take full responsibility for the content of the published article.

\section*{Declaration of competing interests}
The authors have no conflicts to disclose.

\section*{Acknowledgments}
The authors gratefully acknowledge financial support from the VILLUM FONDEN (Grant No. VIL57365). 
The computational resources used in this study were provided by the Danish e-Infrastructure Cooperation (DeiC) National HPC under Project No. DeiC-AU-N5-2026181.

\renewcommand{\thefigure}{A.\arabic{figure}}
\section*{Appendix 1: Validation of LES framework}
\label{App1:LESvalidation}

The LES framework is validated for wind-turbine wakes and flow over hills by reproducing the case in Ref. \cite{zhang_large-eddy_2022}. The reference geometry is scaled up by a factor of 1250, giving a domain of $1500\,\mathrm{m} \times 300\,\mathrm{m} \times 300\,\mathrm{m}$ in the streamwise, spanwise, and vertical directions, respectively. The domain is discretized with $186 \times 120 \times 77$ cells. A two-dimensional cosine hill is placed in the domain, with the surface elevation given by

\begin{equation}
z(x) = H \cos^2\!\left(\frac{\pi x}{2L}\right), \qquad -L \le x \le L,
\label{eq:hill}
\end{equation}
where $H = 25$ m is the hill height, and $L = 125$ m is the half-hill width. A turbine of rotor diameter $D=50$ m and hub height $z_{hub}=50$ m is placed at a streamwise location $5D$ from the hill top. The turbine operates with an axial induction factor of $a=0.25$, and the inflow conditions correspond to a hub-height velocity of $6.1$ m/s and a streamwise turbulence intensity of $6$\%. Inflow conditions are generated in a $2400\,\mathrm{m}$ long recycling zone placed upstream of the main computational domain. It is discretized with 240 cells in the streamwise direction, and its spanwise and vertical grids are identical to those of the main domain.

\begin{figure}[!htbp]
    \centering
    \includegraphics[width=\linewidth]{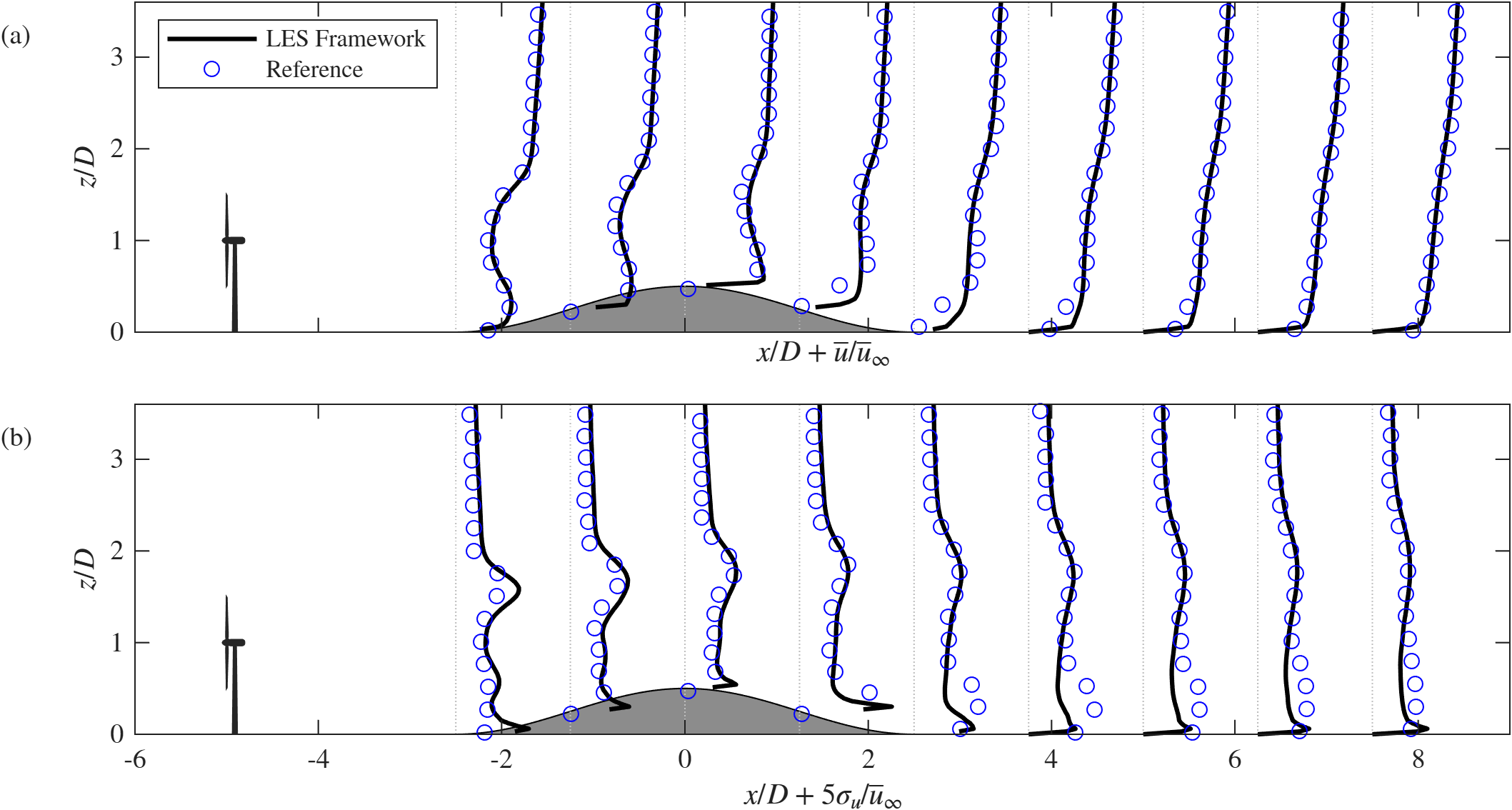}
    \caption{Vertical profiles of the (a) normalized streamwise velocity and (b) streamwise turbulence intensity at different streamwise locations.}
    \label{fig:LES_Validation_profiles}
\end{figure}

Figure~\ref{fig:LES_Validation_profiles} compares the normalized streamwise velocity and streamwise turbulence intensity profiles at several streamwise locations with the reference study. The mean velocity profiles are reproduced closely at all locations. The streamwise turbulence intensity agrees well away from the wall but is under-predicted near the ground. This discrepancy is attributed to the wall model and the limited near-wall resolution, which is an inherent limitation of wall-modelled LES. Overall, the agreement is considered sufficient to validate the framework for the simulations that follow.

\section*{Appendix 2: Grid convergence study}
\label{App2:Grid_convergence}

\begin{figure}[!htbp]
    \centering
    \includegraphics[width=0.9\linewidth]{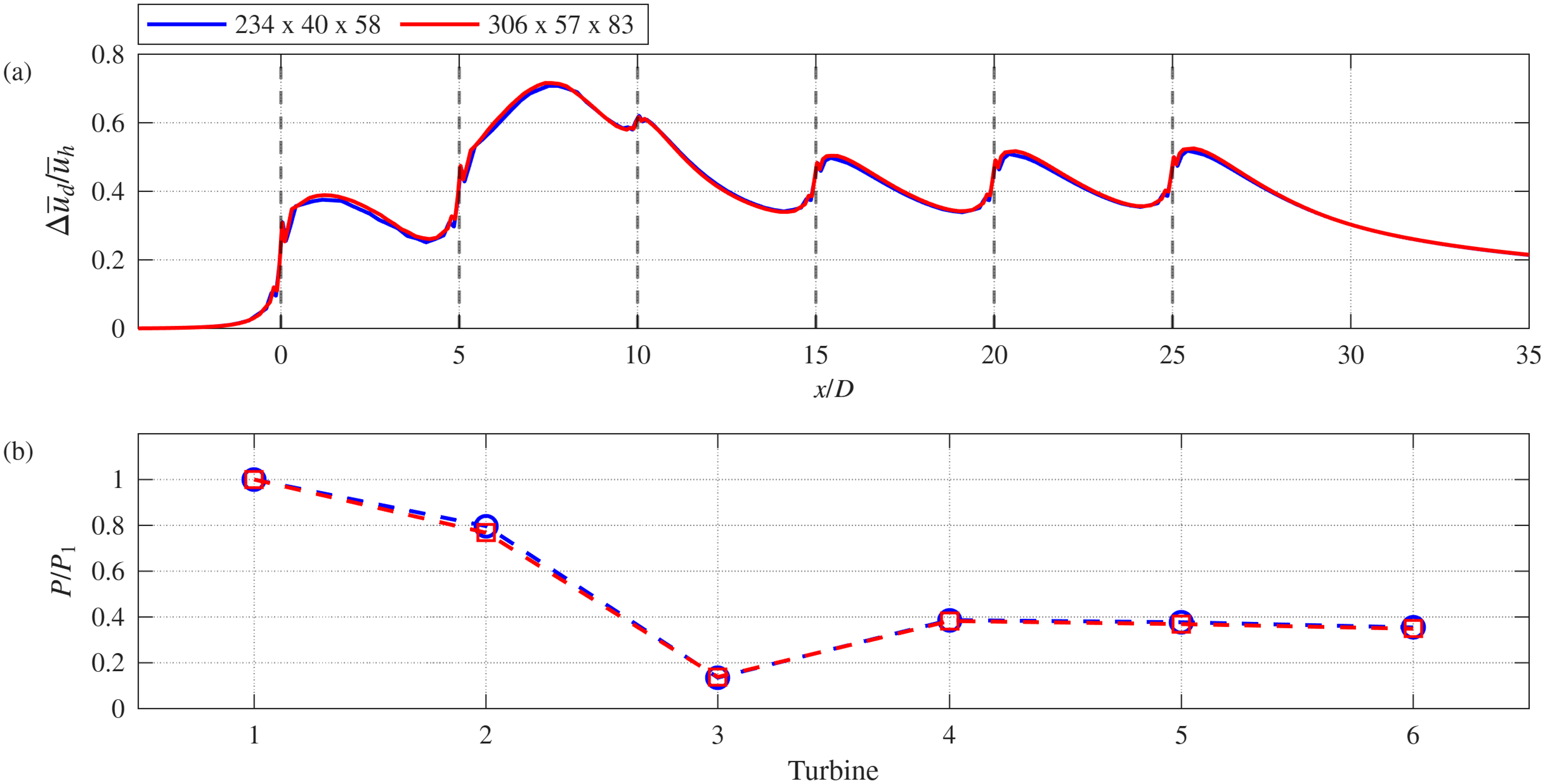}
    \caption{(a) Normalized streamwise velocity deficit, averaged across the rotor area, and (b) normalized power for each turbine position, for different grid resolutions.}
    \label{fig:mesh_convergence}
\end{figure}

The grid sensitivity of the RANS framework has been previously evaluated for the flat case in Ref. \cite{amarloo_progressive_2024} for three resolutions. To assess grid sensitivity following the inclusion of the hill, two grid resolutions previously examined in Ref.~\cite{amarloo_progressive_2024}, namely 234 $\times$ 40 $\times$ 58 and 306 $\times$ 57 $\times$ 83, were re-evaluated. Figure \ref{fig:mesh_convergence} compares the normalized rotor-averaged velocity deficit and normalized power at each turbine location for both grids. Comparable results are obtained for both grid resolutions, with normalized power production exhibiting minimal sensitivity to further mesh refinement. Therefore, the grid size 234 $\times$ 40 $\times$ 58 is adopted for all subsequent simulations with the RANS framework.

\section*{Appendix 3: Validation of $k$--$\omega$--SST--PDA in complex terrain}
\label{App3:ValidationRANS}

\begin{figure}[!htbp]
    \centering
    \includegraphics[width=0.9\linewidth]{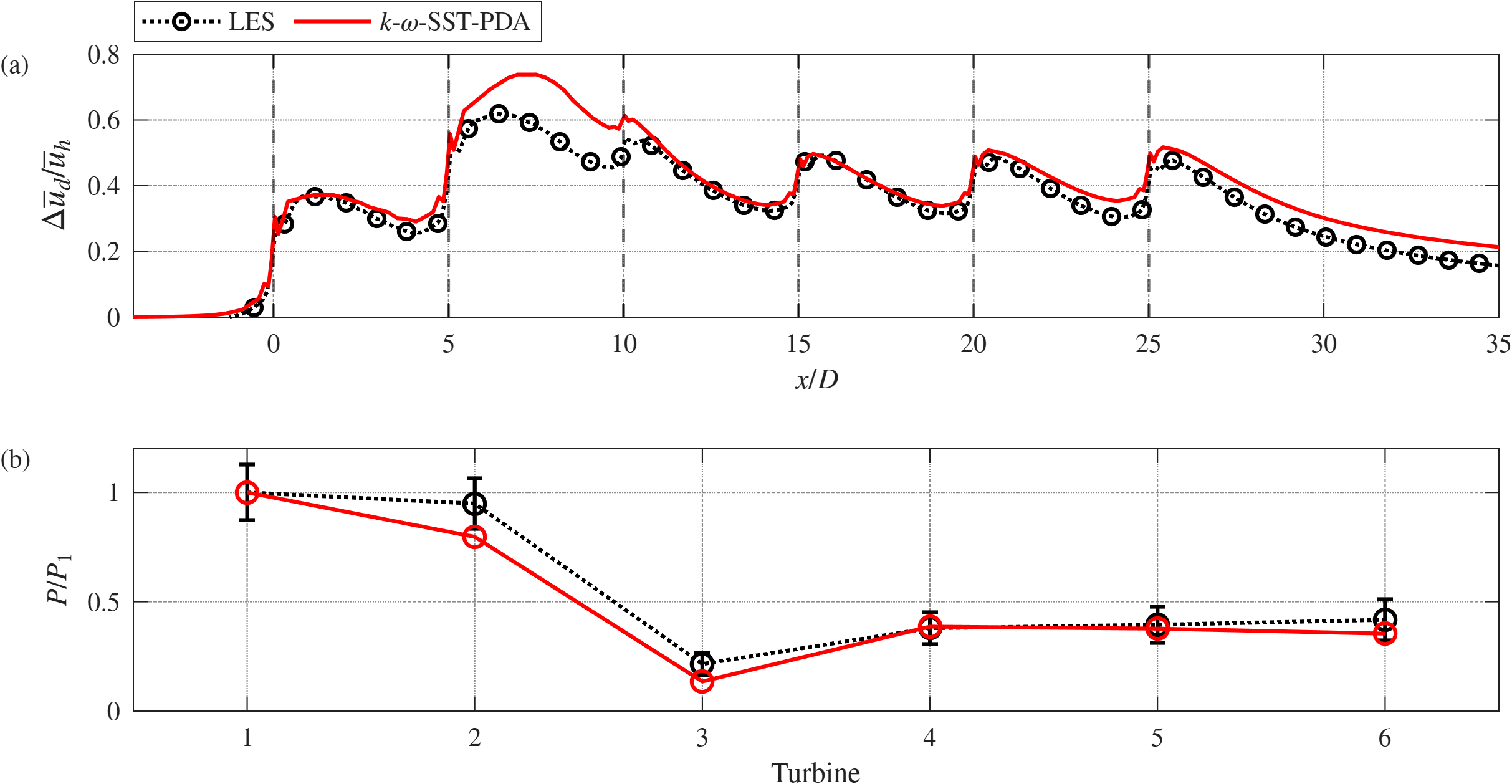}
    \caption{(a) Normalized streamwise velocity deficit, averaged across the rotor area, and (b) normalized power at each turbine position for the considered cases. Dashed lines in (a) indicate the turbine positions, and the vertical bars in (b) show the standard deviations of LES results.}
    \label{fig:HillConfig1_lineresults}
\end{figure}

The $k$--$\omega$--SST--PDA model is assessed for wind-turbine wakes over complex terrain by comparison with the LES results of the present study. Figure~\ref{fig:HillConfig1_lineresults} shows the normalized rotor-averaged velocity deficit across the wind farm and the normalized power at each turbine position. The model predicts the rotor-averaged velocity deficit well across most of the farm, but over-predicts it on the lee side of the hill, likely owing to the influence of turbine-induced forces on TKE. The model also under-predicts the power at turbine positions 2 and 3, consistent with its underprediction of wake recovery upstream. Agreement improves further downstream, although discrepancies reappear towards the rear of the farm, where the model does not capture the enhanced turbulent mixing seen in the LES. Overall, the model satisfactorily reproduces the primary wake characteristics in the wind farm.

\bibliographystyle{elsarticle-num-names} 
\bibliography{Refs.bib}

\end{document}